\documentclass{iopjournal}

\usepackage{amsmath,amssymb}
\usepackage{booktabs}
\usepackage{siunitx}
\newcommand{\justifytext}{%
  \leftskip=0pt
  \rightskip=0pt
  \parfillskip=0pt plus 1fil\relax
}
\DeclareSIUnit\angstrom{\text{\AA}}  

\graphicspath{{figures/}}

\begin{document}

\articletype{Paper}

\title{Fine-tuning universal machine-learning interatomic potentials for
  adsorption isotherms}

\author{Nancy Semwal$^{*}$, Utkarsh Bhardwaj and
  Manoj Warrier}

\affil{Computational Analysis Division, Bhabha Atomic Research Centre,
  Visakhapatnam 531021, India}

\affil{$^*$Author to whom any correspondence should be addressed.}

\email{nancys@barc.gov.in}


\begin{abstract}
\justifytext
Metal-organic frameworks (MOFs) offer chemically tuneable pores for gas adsorption,
and Mg-MOF-74 stands out for one of the highest room-temperature CO\textsubscript{2} uptakes in the literature.
Grand-canonical Monte Carlo simulations are an established method for obtaining
adsorption properties of MOFs and recently, machine-learning interatomic potentials (MLIPs)
have been aiming to bring first-principles energetics to these simulations at a fraction of the cost.
Universal MLIPs are trained on broad, diverse chemistry and their pretrained weights already
encode transferable physics, but none is specialised to a given system. Fine-tuning pretrained
models is a proven machine learning practice for improving accuracy in a specific domain
with less data and compute when compared with training from scratch. In this work, we fine-tune
the foundational models UMA-S and UMA-M on a Density Functional Theory (DFT) dataset for CO\textsubscript{2}
in Mg-MOF-74 and evaluate their energies, forces and adsorption predictions.

Fine-tuning substantially reduces interaction-energy and adsorbate-force errors
for both models, improves agreement with experimental uptake,
and brings the predicted heat of adsorption closer to experiment.
Both models capture Mg-MOF-74's signature open metal sites which are the driver behind its
exemplary low-pressure uptake. To assess the amount of reference data needed to achieve these
improvements, we fine-tune UMA-S on nested subsets of different sizes spanning a range
of CO\textsubscript{2} loadings. These subsets recover much of the improvement
in adsorption predictions using fewer trajectories than the full dataset. The proposed
methodology once again demonstrates the efficacy of targeted fine tuning and can be extended 
to more such host-guest pairs.
\end{abstract}

\justifytext
\setlength{\parindent}{15pt}

\section{Introduction}
\label{sec:intro}
\begin{figure}[tbp]
  \centering
  \includegraphics[width=0.48\linewidth]{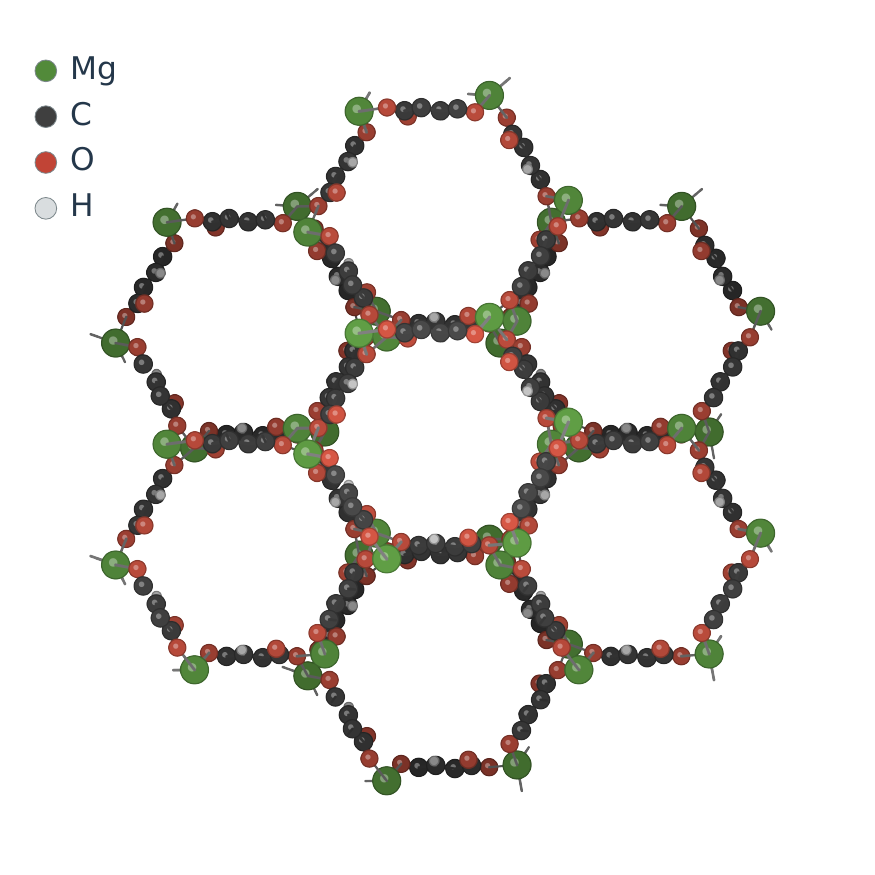}
  \caption{Mg-MOF-74 viewed along its channels. Green Mg atoms provide open
  metal sites that bind CO\textsubscript{2} strongly at low pressure.
}
  \label{fig:framework}
\end{figure}

Metal--organic frameworks (MOFs) are porous crystalline materials assembled
from metal-containing nodes and organic linkers. Their structural and chemical
versatility offers opportunities to tailor adsorption properties for gas
storage and separation, including carbon dioxide capture. Among these
materials, Mg-MOF-74 has been studied extensively for CO\textsubscript{2}
adsorption and provides a well-characterised system for evaluating simulation
methods~\cite{queen2014mof74family,yu2013cpo27}.
Figure~\ref{fig:framework} shows the channel structure and open Mg sites.

The breadth of MOF chemistry makes computational screening valuable for
identifying promising adsorbents and relating their performance to framework
structure~\cite{wilmer2012screening,watanabe2012screening}.
Grand-canonical Monte Carlo (GCMC) simulations are widely used for
this purpose because they can predict adsorption isotherms and related
thermodynamic properties over a range of conditions~\cite{watanabe2012screening,dubbeldam2016raspa}. The reliability of these
predictions depends, however, on the description of interactions between the
framework and adsorbates and among adsorbate molecules. Classical force fields
make extensive sampling practical, but general-purpose force fields such as
the Universal Force Field (UFF)~\cite{rappe1992uff} use the same interaction
parameters across many materials and may not accurately
describe every framework--guest interaction. More
specialised potentials can improve the description, at the cost of developing
parameters for the system of interest~\cite{becker2017polarizable,becker2018uffqeq}.

Density functional theory (DFT) provides an alternative description of these
interactions, with accuracy that depends on the chosen electronic-structure
method, including the treatment of dispersion~\cite{rehak2020dispersion}.
Its computational cost, however, makes direct evaluation throughout a GCMC
simulation computationally demanding. Machine-learning interatomic potentials (MLIPs)
offer a route between these approaches: trained on electronic-structure
calculations, they approximate the underlying potential-energy surface at a
cost compatible with extensive sampling. In recent years, advances in model
architectures and the availability of larger datasets have expanded MLIPs from
potentials trained for individual systems towards models applicable across
multiple chemical domains~\cite{uma2025}. Adsorption-specific datasets such as
ODAC23~\cite{sriram2024odac23} and ODAC25~\cite{sriram2026odac25} provide DFT calculations across diverse MOF--guest
configurations for developing and evaluating these models.

For adsorption, Goeminne \emph{et al.} trained system-specific NequIP~\cite{batzner2022nequip}
potentials from scratch on DFT energies and forces for CO\textsubscript{2} in
Mg-MOF-74 and ZIF-8, obtaining isotherms and heats of adsorption through
GCMC~\cite{goeminne2023nequip}. Universal MLIPs~\cite{batatia2025mace,neumann2024orb,fu2025esen}, pretrained across diverse
atomic environments, offer another path: fine-tuning with targeted reference
data can adapt a model to an adsorption system without training it from
scratch. This adaptation is motivated by systematic deviations found in universal-model
predictions of MOF adsorption, with fine-tuning as the proposed solution~\cite{edwards2026mlipmc}. Lim \emph{et al.}
fine-tuned MACE-MP-0 on the DFT-based GoldDAC dataset and used
Widom insertions to screen MOFs for direct air capture (DAC)~\cite{lim2024golddac}.
Their screening addressed the dilute limit, however, leaving adsorption
isotherms over a range of loadings outside its scope. Moreover, newer foundation models such as the Universal Models for Atoms (UMA)
family~\cite{uma2025} have since become available, with broader pretraining than before. 
UMA~\cite{uma2025} was trained on ODAC25, the largest MOF dataset for DAC applications~\cite{sriram2026odac25}.
ODAC25 extends its precursor ODAC23~\cite{sriram2024odac23} to configurations with multiple
adsorbate molecules, relevant to interactions at finite
loading and UMA has been trained on the ODAC23-overlapping subset of ODAC25. This adsorption-specific pretraining
makes UMA a natural candidate for adaptation: in the MLIP-MC benchmark~\cite{edwards2026mlipmc},
the separately trained fairchem ODAC25 model, trained on the same dataset as UMA, reproduced the reference
CO\textsubscript{2} isotherms for Mg-MOF-74 and ZIF-4 more closely than the
other universal models tested. To the best of our knowledge, the application
of UMA to adsorption isotherms after targeted DFT fine-tuning remains
unexplored; in particular, it is unclear how such adaptation affects isotherms
across loadings and how much reference data it requires.

Therefore, to bridge the gap between fine-tuning a universal potential and
predicting adsorption across loadings, we fine-tune UMA-S and UMA-M on a
DFT dataset for CO\textsubscript{2} in Mg-MOF-74,
compare their energy and force errors and GCMC adsorption predictions with
their pretrained counterparts and experiment, and use loading-diverse
training subsets to assess the data required for adaptation. The aim is to establish how targeted adaptation
of universal potentials translates from improved interaction predictions to
adsorption observables, and where the remaining limitations lie.

\section{Methods}
\label{sec:methods}
\begin{figure}[tbp]
  \centering
  \includegraphics[width=0.70\linewidth]{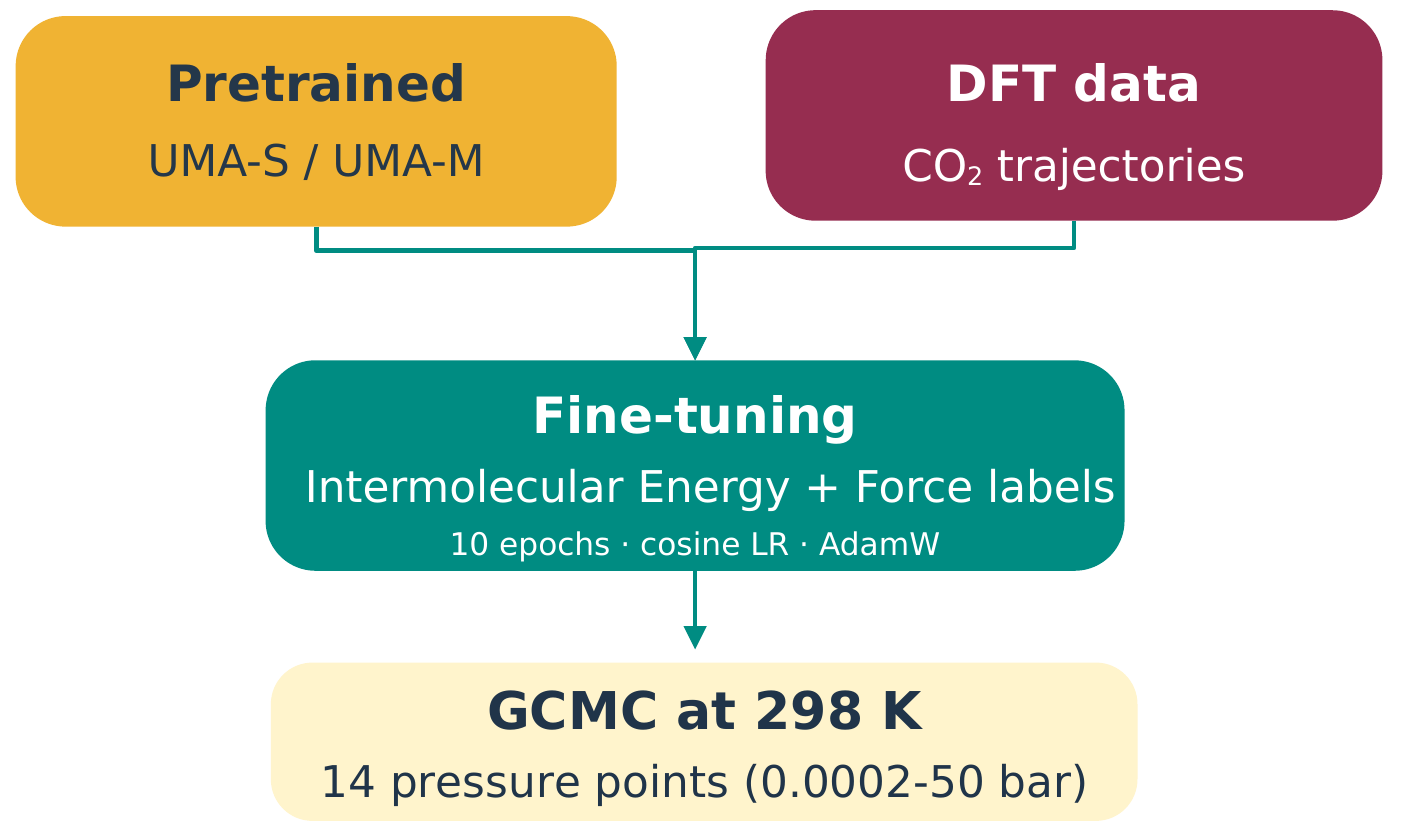}
  \caption{Methodology: base UMA-S and UMA-M models
  are fine-tuned on intermolecular energy and force labels, then used for
  GCMC adsorption simulations at \SI{298}{K}.}
  \label{fig:methodology}
\end{figure}

The workflow in Figure~\ref{fig:methodology} combines base UMA models
with system-specific DFT data, followed by GCMC evaluation.

\subsection{Reference data and energy labels}
We used the Mg-MOF-74/CO\textsubscript{2} reference data released by
Goeminne \emph{et al.}~\cite{goeminne2023nequip}, calculated using the
Perdew--Burke--Ernzerhof (PBE) functional with many-body dispersion (MBD).
The data contains 1000 CO\textsubscript{2} trajectories that were generated by
placing CO\textsubscript{2} molecules at random in
the 54-atom Mg-MOF-74 framework, subject to minimum intermolecular distances.
The Mg van der Waals radius in their exclusion rule was set to \SI{1.0}{\angstrom},
allowing CO\textsubscript{2} atoms to approach the open Mg sites to within
\SI{1.8}{\angstrom}. Each trajectory contains anywhere between 1--15
CO\textsubscript{2} molecules and was optimized using the
Broyden--Fletcher--Goldfarb--Shanno (BFGS) algorithm at the PBE+MBD level.
During optimization, the framework was held fixed and the CO\textsubscript{2}
molecules were treated as rigid. The configurations saved along one
optimization form a \emph{trajectory}; each saved configuration is a
\emph{frame}. Thus, a trajectory contains successive arrangements of the same
number of molecules, from the initial placement toward more favorable adsorption
sites. Retaining intermediate frames provides examples of both high and
low-energy configurations.

\begin{figure}[t]
  \centering
  \includegraphics[width=\linewidth]{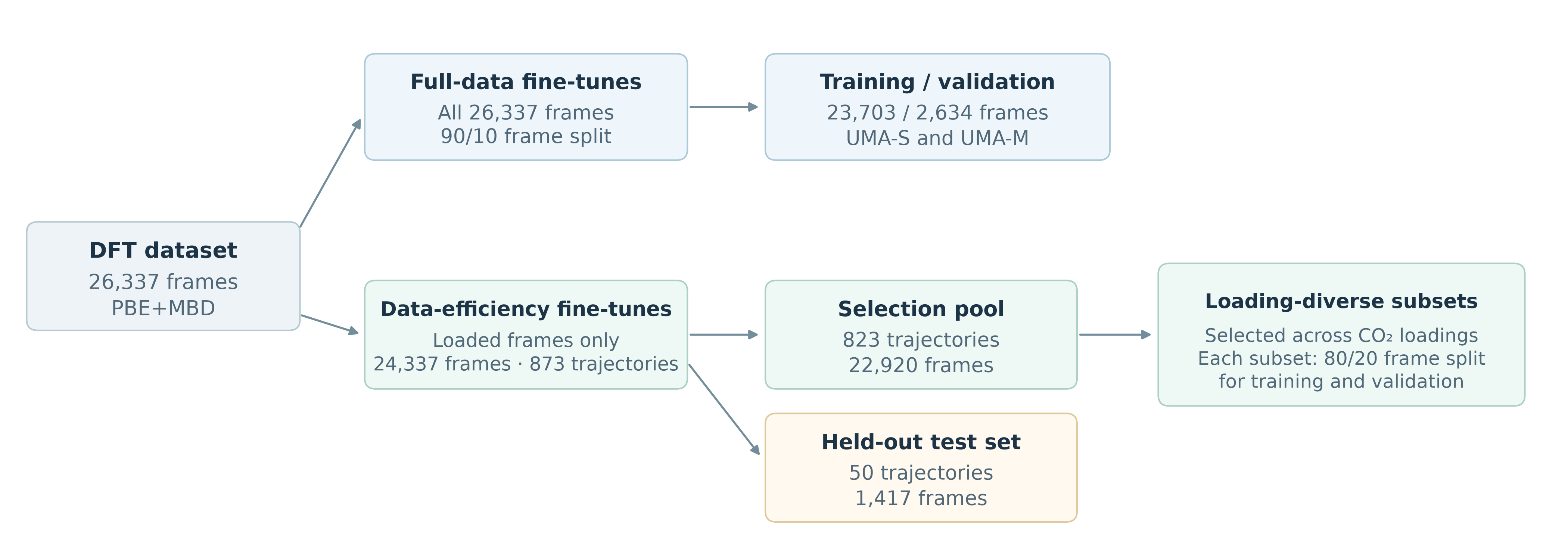}
  \caption{Use of the DFT dataset in the full-data fine-tunes and
    the data-efficiency study.}
  \label{fig:dataset_flow}
\end{figure}

The released PBE+MBD dataset contains \num{26337} frames: \num{24337}
CO\textsubscript{2}-containing frames in 873 trajectories and \num{2000}
bare-framework frames. Figure~\ref{fig:dataset_flow} summarises how these
frames were used in the two studies. Each frame contains atomic positions and
an intermolecular energy. For CO\textsubscript{2}-containing frames, force
labels are provided for the adsorbate atoms; the fixed framework atoms have
zero-valued force labels. The energy label describes the
interaction between the framework and guests and among the guests: it is the
DFT energy of the loaded framework minus the energies of the isolated
framework and isolated CO\textsubscript{2} molecules.

\subsection{Data-efficiency subset selection}
To assess how much reference data is needed for fine-tuning, we performed a second
fine tune campaign for UMA-S. From the full pool, we constructed
training subsets spanning different CO\textsubscript{2} loadings.
We grouped the trajectories by their number $k=1,\ldots,15$ of
CO\textsubscript{2} molecules per 54-atom framework cell. For discussion, we
refer to $k=1$--3 as low, $k=4$--9 as intermediate and $k=10$--15 as high
loading. Trajectories were selected in a round-robin sequence across the
individual loading groups. This approach promotes coverage of different
loadings in the smaller subsets. We took nested
prefixes of $N=10,50,100,200,500,750$ trajectories, retaining all frames of
each selected trajectory.

To distinguish configurations within each loading group, we used features
learned by the base UMA-S model~\cite{uma2025}. Reusing a model's
internal representations as feature vectors allows configurations to be
compared in a space informed by the model's learned description of atomic
environments. For each frame, we extracted the $9\times128$ per-atom features
from the UMA-S backbone, before the energy and force output heads, and
flattened them to 1152 components per atom. These features encode the atom's
environment in the loaded framework; their individual components are learned
quantities rather than prescribed geometric descriptors. We averaged the
features over all CO\textsubscript{2} atoms in the frame and then over the
frames in each trajectory, giving one 1152-component vector per trajectory.

\begin{figure}[tbp]
  \centering
  \includegraphics[width=\linewidth]{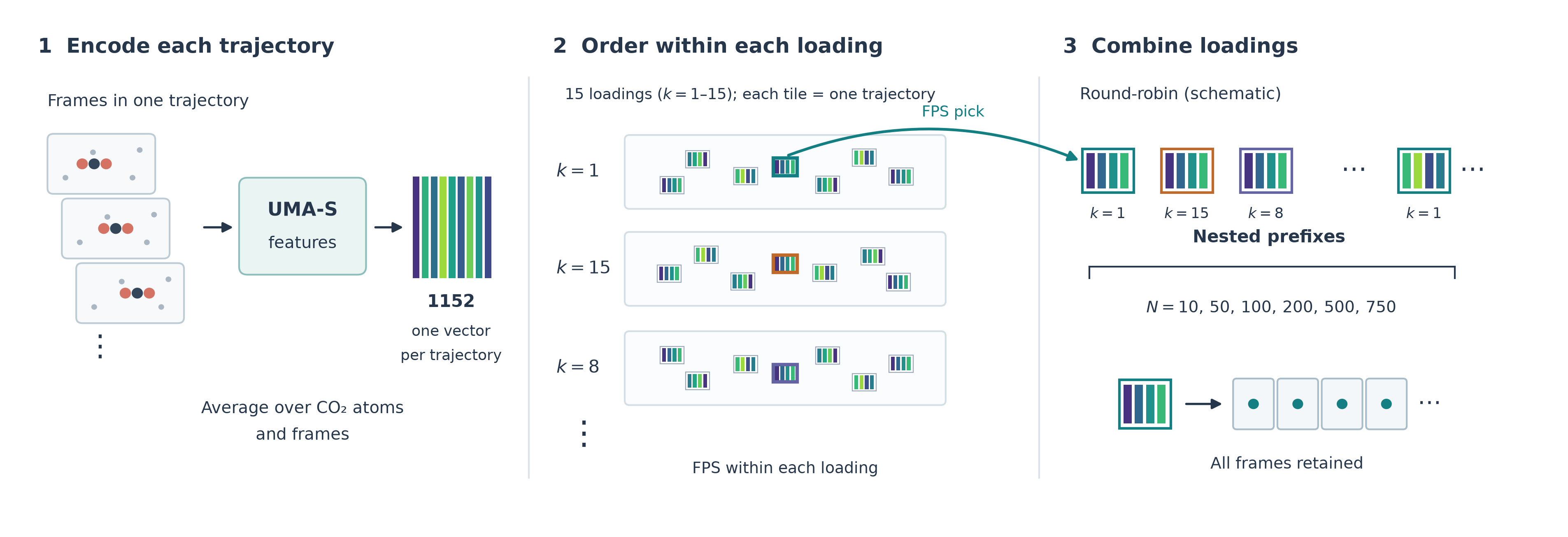}
  \caption{Loading-diverse trajectory selection. UMA-S features are averaged
    over CO\textsubscript{2} atoms and frames to give one vector per trajectory.
    FPS orders the vectors within each loading group, where $k$ is the number
    of CO\textsubscript{2} molecules per framework cell. The arrow follows an
    example vector into the round-robin sequence. Vector positions and the
    sequence are schematic; all 15 loading groups are used. Nested subsets
    retain all frames of each selected trajectory.}
  \label{fig:loading_selection}
\end{figure}

Within each loading group, we ordered these vectors by greedy farthest-point
sampling (FPS). Starting with the trajectory closest to the group centroid,
FPS repeatedly selects the trajectory whose vector is farthest, in Euclidean
distance, from its nearest already-selected vector. This favours a spread of
learned environments within each loading. The round-robin step combines the
group orderings into the final nested subsets (Figure~\ref{fig:loading_selection}).

The data-efficiency study excluded the bare-framework frames
and reserved 50 whole CO\textsubscript{2} trajectories as a common test set, leaving 823 trajectories for
subset selection. This ensured that the test trajectories were excluded from all subset
fine-tunes. The separate full-data fine-tunes used a random 90/10 frame-level
training and validation split, including the bare-framework frames; the 50
test trajectories were not held out from those fine-tunes.

\subsection{UMA fine-tuning}
The full-data fine-tunes started from UMA-S-1p1 and UMA-M-1p1
checkpoints~\cite{uma2025}, using the reference PBE+MBD energy and force labels. Fine-tuning used a weighted energy--force
loss, with coefficients of 20 for the per-atom energy mean absolute error (MAE) and
2 for the force-vector L2 error. We used AdamW with a batch size of 2, an
initial learning rate of $4\times10^{-4}$, a weight decay of $10^{-3}$ and
a cosine learning-rate schedule over \num{10} epochs.

For the data-efficiency study, each subset fine-tune restarted from the same
foundation UMA-S-1p1 checkpoint. The selected frames were randomly split 80/20
into training and validation sets, and the best validation checkpoint was used
for GCMC. The subset fine-tunes used a common training recipe and a budget of approximately
\num{120000} optimiser steps, matching the ten-epoch full-data UMA-S schedule.
A cosine learning-rate schedule spanned the planned budget, with early stopping
based on validation loss. Frame-level energy and adsorbate-force errors
between subset sizes were compared on the common held-out 50 trajectory test set.

\subsection{Grand-canonical Monte Carlo}
We evaluated each potential using the same rigid-framework grand-canonical
Monte Carlo (GCMC) workflow. Our in-house \texttt{kanad} framework~\cite{bhardwaj2025kanad} was
extended through its \texttt{kosh\_mof} module to prepare and manage the
calculations on an HPC system. The module invokes the open-source
\texttt{mlip\_mc} framework~\cite{edwards2026mlipmc} to perform the GCMC
simulations with UMA-S or UMA-M energy evaluations. To reduce
finite-size effects associated with periodic images, we used a
$2\times2\times2$ replication of the 54-atom primitive Mg-MOF-74 cell,
yielding 432 framework atoms and 48 Mg sites. CO\textsubscript{2} used the rigid TraPPE
model~\cite{trappe1998co2}. Peng--Robinson fugacities were used at
\SI{298}{K}. Following Edwards \emph{et al.}~\cite{edwards2026mlipmc}, the 14 pressure
points were $0.0002,0.001,0.005,0.02,0.05,0.1,0.2,0.5,1,2,5,10,20,50$
bar; each used \num{10000} equilibration and \num{200000} production
steps. Framework atoms and the cell remained fixed for all isotherms.

\subsection{Adsorption observables}
Let $n_{\rm ads}$ be the instantaneous number of adsorbed
CO\textsubscript{2} molecules. We then computed absolute CO\textsubscript{2} uptake from its production-window
mean and the framework mass $M_{\rm box}=\SI{5826.4}{g/mol}$:
\begin{equation}
 q=\frac{1000\langle n_{\rm ads}\rangle}{M_{\rm box}}\quad\text{mol kg}^{-1}.
\end{equation}
For comparison with experiment, the simulated absolute uptake was converted
to excess uptake.

We estimated the isosteric heat of adsorption $Q_{\rm st}$ from
grand-canonical energy--number fluctuations~\cite{frenkel2002understanding},
\begin{equation}
 Q_{\rm st}=RT-
 \frac{\operatorname{Cov}(U_{\rm int},n_{\rm ads})}
      {\operatorname{Var}(n_{\rm ads})},\label{eq:qst}
\end{equation}
where $R$ is the molar gas constant, $T$ is the temperature, and
$U_{\rm int}$ is the intermolecular interaction energy. The covariance
$\operatorname{Cov}(U_{\rm int},n_{\rm ads})$ and variance
$\operatorname{Var}(n_{\rm ads})$ are evaluated over the production-step
series. For the fine-tuned models, the energy is the direct model output.

\section{Results}
\label{sec:results}
\subsection{Energy and force errors after fine-tuning}
We evaluated the base and fine-tuned models on the same 
validation frames from the random frame-level split described in
section~\ref{sec:methods}. Table~\ref{tab:validation_errors} compares their
predictions with the PBE+MBD reference labels. For each base model, we
obtain the interaction energy by subtracting its bare-framework energy and
the appropriate number of isolated CO\textsubscript{2} reference energies
from its loaded-system energy:
\begin{equation}
 E_{\rm int}=E_{\rm framework+CO_2}-E_{\rm framework}-nE_{\rm CO_2},
 \label{eq:interaction_energy}
\end{equation}
where $n$ is the number of CO\textsubscript{2} molecules and $E_{\rm CO_2}$
is the isolated-molecule reference energy. The fine-tuned models predict the
interaction energy directly. We calculate the energy mean absolute error (MAE) across all
frames against the corresponding reference interaction energies, including
bare-framework frames. Fine-tuning reduces the energy MAE from
\SI{0.576}{eV} to \SI{0.0187}{eV} per frame for UMA-S, and from
\SI{0.371}{eV} to \SI{0.00751}{eV} per frame for UMA-M.

The force MAE is calculated over the Cartesian force components of the
CO\textsubscript{2} atoms in the loaded frames, comparing the model's raw
predicted forces with the supplied force labels. The resulting errors are
\SI{0.778}{eV/\angstrom} and \SI{0.00771}{eV/\angstrom} for base
and fine-tuned UMA-S, respectively, and \SI{0.769}{eV/\angstrom} and
\SI{0.00459}{eV/\angstrom} for base and fine-tuned UMA-M. These
results demonstrate a substantial improvement in reproducing the PBE+MBD
reference: fine-tuning reduces the interaction-energy MAE by approximately
31-fold for UMA-S and 49-fold for UMA-M. The fine-tuned models also reproduce
the supplied adsorbate-force labels with MAEs below
\SI{0.008}{eV/\angstrom}. UMA-M achieves the lower errors of the two models
for both quantities.

\begin{table}[t]
  \centering
  \caption{Frame-level validation errors for the base and fine-tuned
    UMA models on the same frames. Interaction-energy MAEs are calculated directly
    against the reference labels; base energies use bare-framework and
    isolated CO\textsubscript{2} reference energies. Force MAEs compare raw
    predicted forces with the supplied labels, pooled over Cartesian
    components of adsorbate atoms.}
  \label{tab:validation_errors}
  \begin{tabular}{|l|c|c|c|c|}
    \hline
    & \multicolumn{2}{c|}{Energy MAE (eV/frame)}
    & \multicolumn{2}{c|}{Force MAE (eV/\AA)} \\
    \cline{2-5}
    Model & Base & Fine-tuned & Base & Fine-tuned \\
    \hline
    UMA-S & 0.576 & 0.0187 & 0.778 & 0.00771 \\
    \hline
    UMA-M & 0.371 & 0.00751 & 0.769 & 0.00459 \\
    \hline
  \end{tabular}
\end{table}

\subsection{CO\textsubscript{2} adsorption and isosteric heat}
\begin{figure}[tbp]
  \centering
  \includegraphics[width=\linewidth]{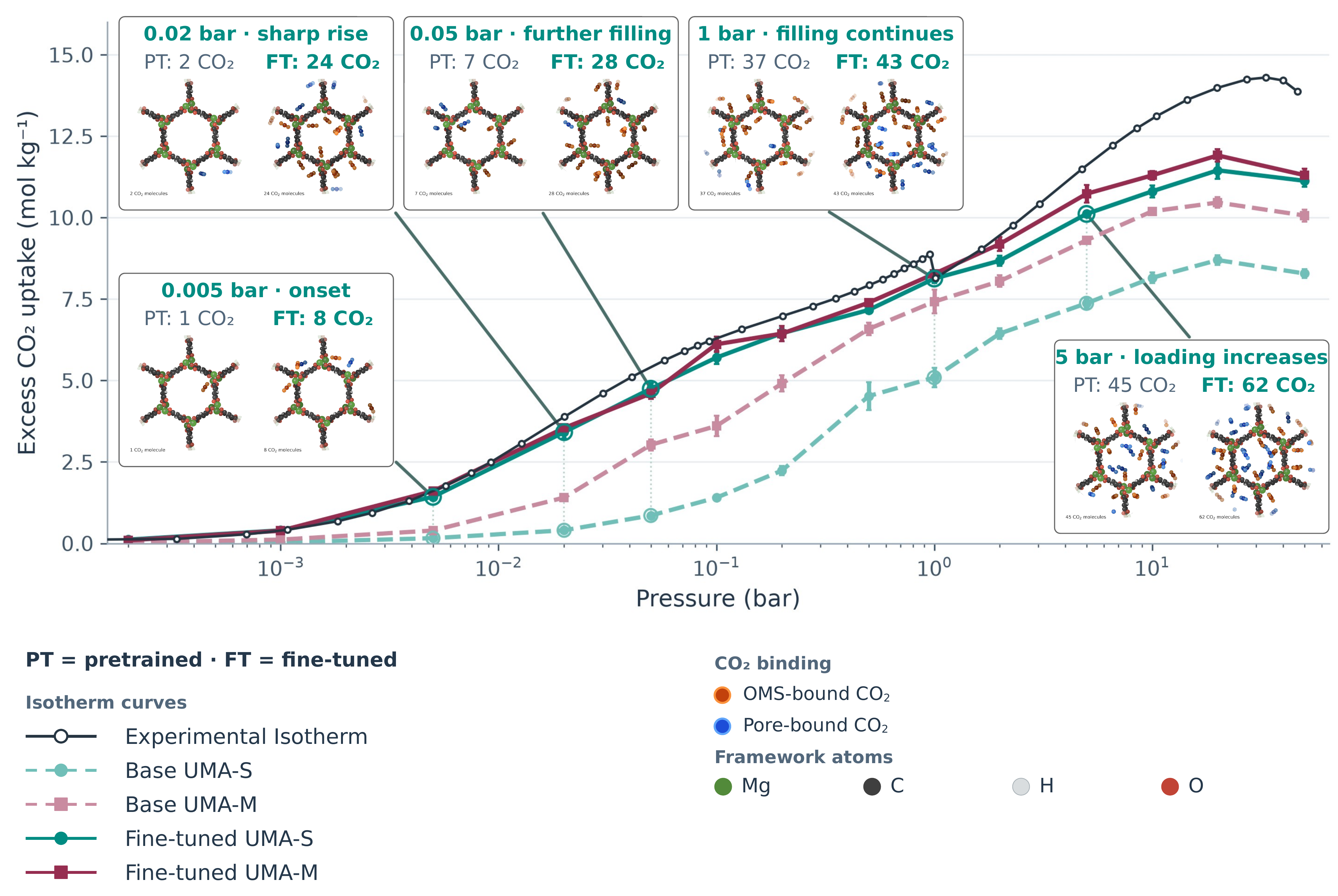}
  \caption{CO\textsubscript{2} adsorption in Mg-MOF-74 at \SI{298}{K}.
  The isotherm plots the excess uptake for base and fine-tuned UMA-S and UMA-M, compared
  with the experimental isotherms ~\cite{queen2014mof74family, yu2013cpo27,dietzel2009cpo27}.
  The paired GCMC snapshots show the molecule count at the indicated pressure with the pretrained 
  (PT) and fine-tuned (FT) models. Orange and blue distinguish OMS-bound
  and pore-bound CO\textsubscript{2}, respectively; framework atoms are
  coloured as indicated in the legend.
  }
  \label{fig:isotherm}
\end{figure}

We next examine the consequences of fine-tuning for
adsorption isotherms. Figure~\ref{fig:isotherm} compares the base and fine-tuned UMA models
with experiments for Mg-MOF-74 at \SI{298}{K}. It is to be noted that experiments report excess
uptake relative to the bulk gas occupying the pores, whereas a GCMC simulation counts all
adsorbed molecules. We therefore convert the simulated absolute uptake to
excess uptake for comparison with experiment using the following equation:
\begin{equation}
 q_{\rm excess}=q_{\rm absolute}-\rho_{\rm bulk}V_{\rm pore},
 \label{eq:excess_uptake}
\end{equation}
where $\rho_{\rm bulk}$ is the bulk CO\textsubscript{2} molar density,
calculated using the Peng--Robinson equation of state at \SI{298}{K}, and
$V_{\rm pore}=\SI{0.65}{cm^3/g}$ is the empty-crystal pore volume reported by
Yu \emph{et al.}~\cite{yu2013cpo27}. The difference between absolute and
excess uptake is negligible at low pressures and grows as the pressure rises.

\begin{figure}[tbp]
  \centering
  \includegraphics[width=\linewidth]{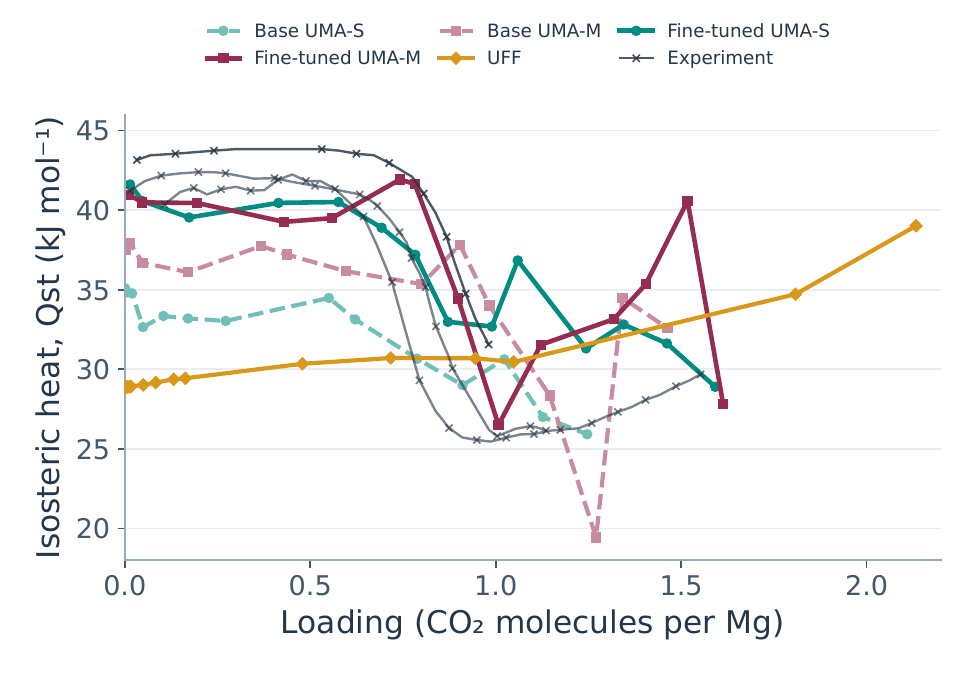}
  \caption{Isosteric heat versus loading per Mg site with the base and fine tuned UMA-S
  and UMA-M models at \SI{298}{K}, compared with the experiments~\cite{queen2014mof74family, yu2013cpo27,dietzel2009cpo27}
  and simulations with UFF~\cite{becker2018uffqeq}.}
  \label{fig:qst_plot}
\end{figure}

As seen in Figure~\ref{fig:isotherm}, fine-tuning moves the UMA-S
isotherm substantially towards the experimental ground truth, with closer agreement in the 
low-pressure part of the curves. GCMC snapshots at the various pressure points in Figure~\ref{fig:isotherm} depict that the fine
tuned models start adsorbing CO\textsubscript{2} molecules right from the onset and the trend
continues thereafter. At \SI{0.1}{bar}, the excess uptake increases from a meagre \SI{1.40}{mol/kg} 
with the pre-trained UMA-S to \SI{5.70}{mol/kg} with our fine-tuned UMA-S, against
the experimental \SI{6.30}{mol/kg}. This remarkable low-pressure regime agreement points
to the fact that UMA-S successfully learned the presence of open metal sites (OMS) in Mg-MOF-74.
These OMS are the reason behind Mg-MOF-74's exemplary uptake and this 
enthalpy profile is the thermodynamic fingerprint that any simulation must reproduce (see further).
The isosteric heat of adsorption ($Q_{\rm st}$) versus uptake per Mg atom plot in Figure~\ref{fig:qst_plot} 
shows UMA-S succeeds in this task and we observe a similar agreement between the UMA-S 
and the experimental curves. The \SI{1}{bar} uptake value, \SI{8.13}{mol/kg}, has also moved nearer to the experimentally measured \SI{8.95}{mol/kg}
up from \SI{7.42}{mol/kg} with the pre-trained model. Fine-tuning UMA-M too shows similar 
agreement with experiment. At \SI{0.1}{bar},
the excess uptake rises from \SI{3.60}{mol/kg} to \SI{6.11}{mol/kg}; at
\SI{1}{bar}, it rises from \SI{7.42}{mol/kg} to \SI{8.28}{mol/kg}. 

It is observed that while both the fine-tuned models capture much of the low-pressure
uptake missed by their pretrained counterparts, both remain below the high-pressure 
experimental measurements.
Goeminne \emph{et al.}~\cite{goeminne2023nequip} isotherms too exhibit the same behavior in
the high pressure range with uptake values consistently lower than the experiments.
The fine-tunes thus reproduce their PBE-MBD reference which is itself short at saturation.
Training coverage can be ruled out as one of the explanations of this deficit since the PBE-MBD
data provided 0--15 CO\textsubscript{2} per cell, giving ample representation to the dense regime.

\subsection{Binding at open Mg sites}
\begin{figure}[tbp]
  \centering
  \includegraphics[width=0.82\linewidth]{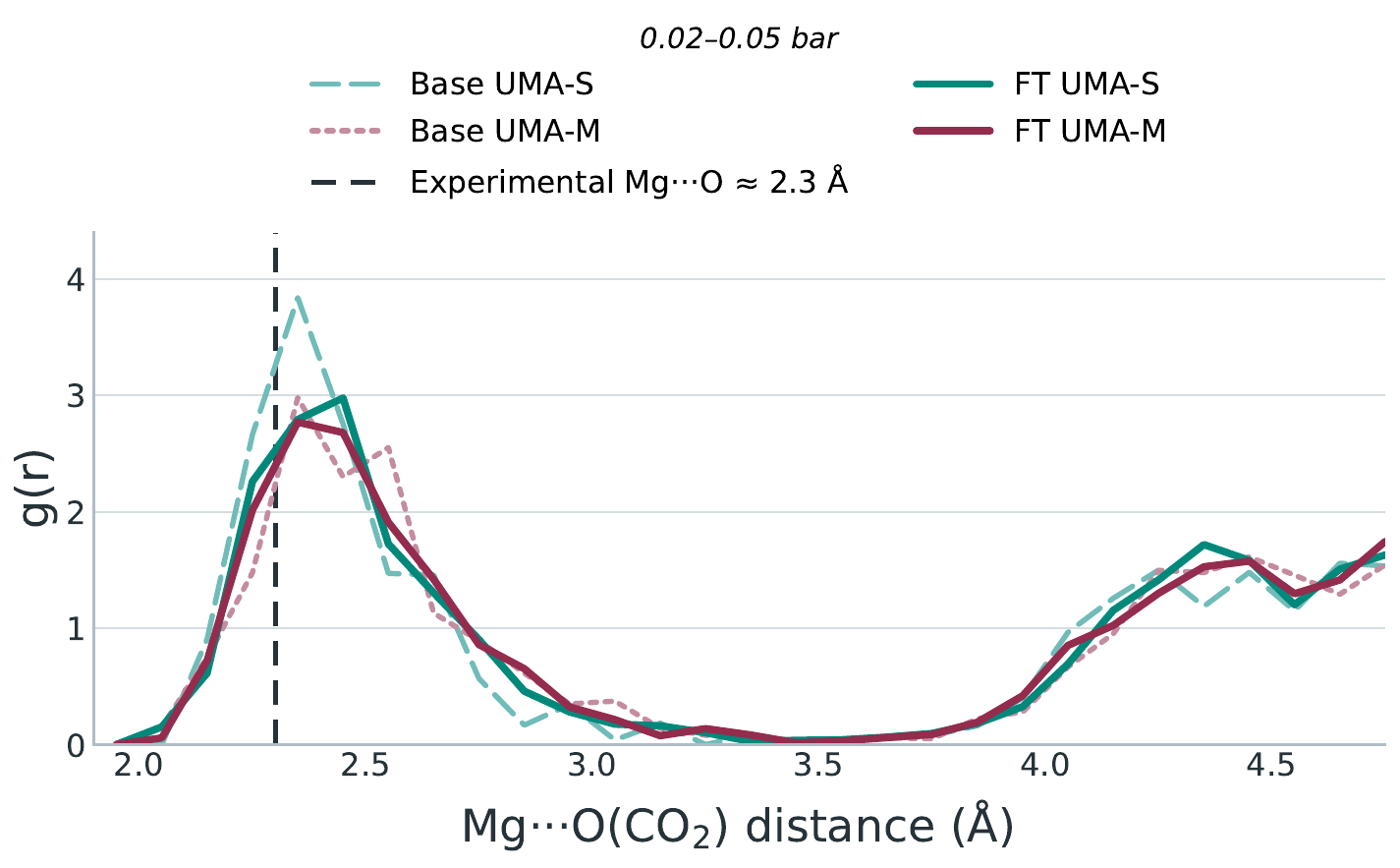}
  \caption{Binding at open Mg sites.
  Mg--O radial distribution functions for base
  and fine-tuned UMA-S and UMA-M at \SIrange{0.02}{0.05}{bar}.
  The dashed vertical line marks the experimental distance of approximately
  \SI{2.3}{\angstrom} from neutron diffraction at \SI{10}{K}\cite{queen2014mof74family}.}
  \label{fig:binding}
\end{figure}

Figure~\ref{fig:binding} compares the Mg--O radial
 distributions before and after fine-tuning. The primary binding region
remains close to the experimental \SI{10}{K} neutron diffraction Mg--O distance of approximately 
\SI{2.3}{\angstrom}\cite{queen2014mof74family}. It is interesting 
to see that even the base models were able to locate the Mg--O binding region
as they peak around in the same region as the experiments. Thus fine-tuning improved the
adsorption kinetics while retaining the Mg--O binding geometry its
pretrained counterpart.

\subsection{Data efficiency and selection of training trajectories}
The practical value of a system-specific potential depends not only on its
accuracy, but also on the amount of expensive DFT data needed to attain
it. We therefore next investigate how many PBE+MBD trajectories are required for
UMA-S to reproduce the CO\textsubscript{2} adsorption isotherm and whether
additional trajectories continue to improve the prediction. A model that
reaches the full-data result with fewer trajectories could reduce the cost of
developing accurate adsorption potentials for new systems. We evaluate
loading-diverse subsets across a range of trajectory counts, compare their
force errors on the same 50 held-out trajectories, and assess their adsorption
predictions against experiment and the full-data fine-tune.

Loading-diverse selection includes all 15 nonzero CO\textsubscript{2} loading
levels by $N=50$. Approximately 72\% of the selected frames contain five or
more molecules at $N=50$, 100 and 200, providing examples of both dilute and
crowded configurations in the smaller subsets.

\begin{figure}[tbp]
  \centering
  \includegraphics[width=0.85\linewidth]{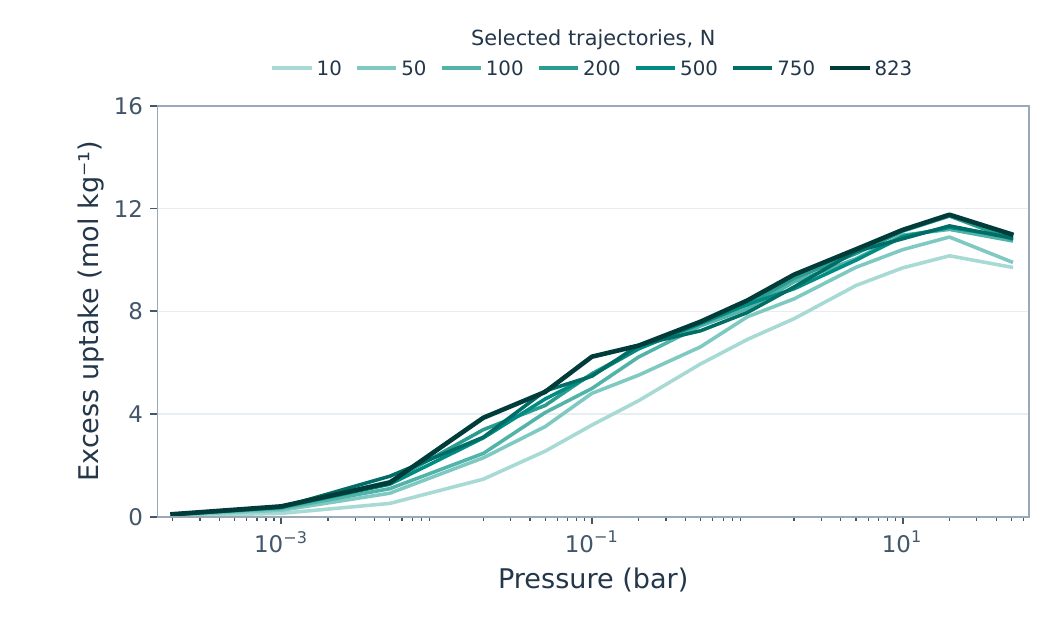}
  \caption{Excess uptake isotherms for loading-diverse UMA-S fine-tunes using
  $N=10$, 50, 100, 200, 500, 750 and 823 selected trajectories. The $N=823$
  fine-tune uses the full trajectory pool available to the data-efficiency
  study. Darker teal shades indicate larger subsets. All isotherms are calculated
  at \SI{298}{K}}
  \label{fig:de_isotherms}
\end{figure}

The subset isotherms move towards experiment as training data are added
(Figure~\ref{fig:de_isotherms}). At \SI{0.1}{bar}, absolute uptake increases
from \SI{3.57}{mol/kg} for $N=10$ to \SI{5.57}{mol/kg} for $N=200$;
the experimental excess uptake is \SI{6.30}{mol/kg}, and the correction
between absolute and excess uptake is negligible at this pressure as discussed earlier. The
$N=200$, 500, 750 and 823 curves are close to one another over much of the
pressure range.

\begin{figure}[tbp]
  \centering
  \includegraphics[width=0.85\linewidth]{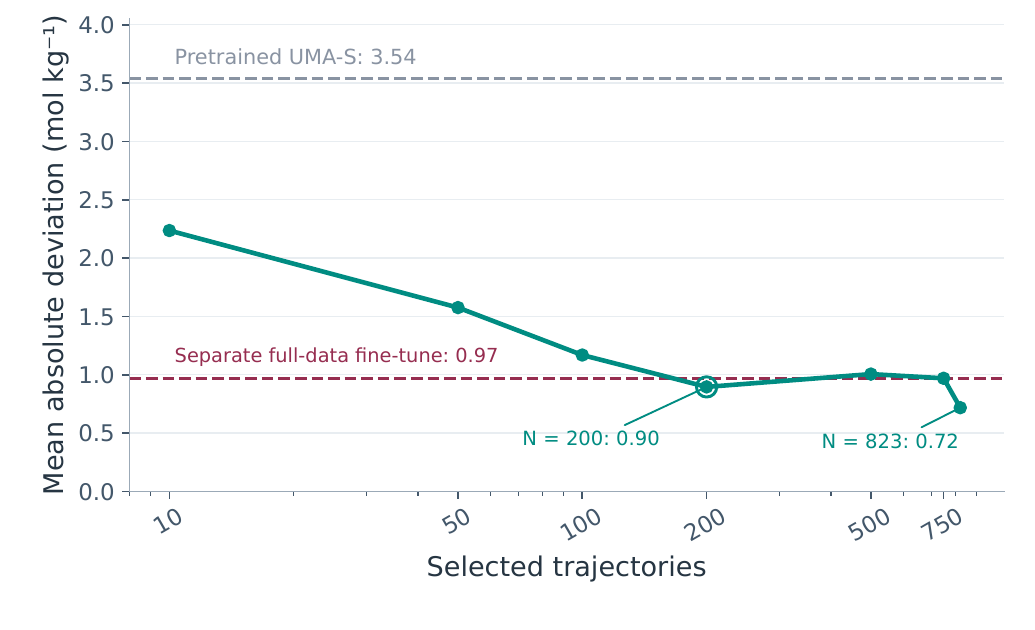}
  \caption{Mean absolute deviation of excess uptake from experiment across
  the 14 simulated pressures versus the number of selected trajectories.
  The teal curve shows loading-diverse fine-tunes, including the $N=823$
  full-pool fine-tune. The grey and burgundy dashed lines show the mean absolute
  deviation for base UMA and the separate full-data fine-tune reference values, respectively.
  The corresponding subset isotherms are shown in figure~\ref{fig:de_isotherms}.}
  \label{fig:de_gap}
\end{figure}

To summarise the change across the pressure grid, we calculated the mean
absolute deviation from the experimental excess uptakes at the
14 simulated pressures. It decreases from \SI{3.54}{mol/kg} for base
UMA-S to \SI{2.24}{mol/kg} for $N=10$ and \SI{0.90}{mol/kg} for $N=200$;
$N=500$ and 750 give 1.01 and \SI{0.97}{mol/kg}, respectively, while the
fine-tune using the full pool of 823 trajectories gives \SI{0.72}{mol/kg}.
The separate full-data UMA-S fine-tune gives \SI{0.97}{mol/kg}.
Figure~\ref{fig:de_gap} shows the mean absolute deviation against the
number of selected trajectories, with base and full-data references.


\section{Discussion}
\label{sec:discussion}
The results support a clear, two-part reading. Fine-tuning succeeds at the
task it was given: it reproduces the reference interaction energies and
forces, and it transfers that improvement to Mg-MOF-74's adsorption isotherm in the
regime where the chemistry of its open metal site dominates. Fine-tuning 
reduces the frame-level interaction-energy error by more than an
order of magnitude and brings the adsorbate-force error below
\SI{0.01}{eV/\angstrom} (Table~\ref{tab:validation_errors}). Its effect on
adsorption is comparably direct. At \SI{0.1}{bar}, the excess uptake of UMA-S
rises from \SI{1.40}{mol/kg} to \SI{5.70}{mol/kg} against an experimental
\SI{6.30}{mol/kg}, and UMA-M improves from \SI{3.60}{mol/kg} to
\SI{6.11}{mol/kg}. Above roughly \SI{5}{bar}, both fine-tuned models fall below experiment, as
does the PBE+MBD NequIP potential trained on the
same data \cite{goeminne2023nequip}.

The deficit is not an
excess-uptake convention. At \SI{50}{bar} the bulk
correction is \SI{1.99}{mol/kg}; the absolute uptakes of the fine-tunes,
\SI{13.12}{mol/kg} for UMA-S and \SI{13.29}{mol/kg} for UMA-M, are already
below the experimental excess of \SI{13.64}{mol/kg}. No choice of pore volume
in the measured \SIrange{0.63}{0.66}{cm^3/g} range can close the gap, because
the gap is present before the conversion is applied. Second, it is not a
training-coverage problem. The reference dataset spans 0--15
CO\textsubscript{2} per primitive cell, equivalent to
0--\SI{20.6}{mol/kg}, and 30\% of its frames lie at or above
\SI{13.7}{mol/kg}; the dense regime that determines saturation was well
represented in the fit.

The similar high-pressure underprediction by the fine-tuned UMA models
and the PBE+MBD NequIP potential suggests that part of the discrepancy may
arise from their shared reference description or rigid-framework treatment.
At higher loadings, guest–guest interactions and the framework’s response to
a crowded pore may become increasingly relevant. These effects could contribute
to the remaining gap with experiment, although the present results do not
isolate their roles or establish which contributions require a more accurate treatment.

The subset study gives a second, practical take-home. Loading-diverse
selection recovers most of the full-data improvement from a fraction of the
trajectories: the mean absolute deviation from experiment falls from
\SI{3.54}{mol/kg} for base UMA-S to \SI{0.90}{mol/kg} at $N=200$
trajectories, compared with \SI{0.97}{mol/kg} for the full-data model.
Thus, spanning the loading range is the first design rule of trajectory
selection.

\section{Conclusion}
\label{sec:conclusion}
In this work, we fine tuned UMA-S and UMA-M MLIPs on PBE+MBD reference data
for CO\textsubscript{2} in Mg-MOF-74 and derived adsorption isotherms with the
fine tuned potentials at \SI{298}{K} with GCMC simulations. Fine tuning improved
the interaction-energy and adsorbate-force predictions and brought GCMC predictions
of the adsorption closer to experiment. Both models
recover much of the low-pressure uptake missed by their pretrained
counterparts and predict low-loading heats of adsorption closer to experiment.
These results narrow the domain gap between broadly base universal
potentials and the system-specific interaction energetics needed to describe
CO\textsubscript{2} adsorption at the open Mg sites of Mg-MOF-74.

The loading-diverse subset study shows that much of the adsorption improvement
can be recovered with a fraction of the available reference trajectories,
supporting targeted data selection as a route to reducing the DFT cost of
adapting universal potentials. This work focused on one MOF and adsorbate
however the approach can be extended across framework chemistries, guest
species and adsorption conditions.
\section*{Acknowledgments}
We acknowledge the HPC team at CAD for the HPC maintenance.

\section*{Author contributions}
N. S. initiated the project, performed all the calculations
and wrote the manuscript. U. B. contributed in developing the methodology and refining the manuscript. 
M. W. supervised and guided the project and reviewed the manuscript.

\section*{Data availability}
The fine-tuned model checkpoints, analysis scripts and simulation outputs 
are being prepared for public release. Links will be added in a future version of this manuscript.

\bibliographystyle{unsrt-nonote}
\bibliography{refs}

\end{document}